\documentclass[prd,onecolumn,superscriptaddress,amsmath,amssymb,floatfix,nofootinbib]{revtex4-2}
\usepackage{graphicx}
\usepackage{bm}
\usepackage{tikz}
\usetikzlibrary{decorations.pathmorphing,positioning,calc}
\tikzset{
 dm/.style={thick},
 med/.style={thick,dashed},
 photon/.style={thick,decorate,decoration={snake,amplitude=1.6pt,segment length=6pt}},
 vtx/.style={circle,fill=black,inner sep=1.3pt},
 bg/.style={draw,thick,circle,inner sep=2.2pt,path picture={\draw (path picture bounding box.south west)--(path picture bounding box.north east) (path picture bounding box.north west)--(path picture bounding box.south east);}},
 lab/.style={font=\small}
}

\usepackage[colorlinks=true,linkcolor=blue,citecolor=blue,urlcolor=blue]{hyperref}

\begin{document}

\title{Cosmic birefringence from oscillating dark matter without washout}

\author{Iman Motie}
\email{iman.motie@utoulouse.fr}
\affiliation{Universit\'e de Toulouse, UPS-OMP, IRAP, CNRS, F-31400 Toulouse, France}

\date{\today}

\begin{abstract}
We investigate cosmic birefringence generated by oscillating dark matter through an
effective quadratic coupling to photons, motivated by the hint of an isotropic rotation
$\beta\simeq0.3^\circ$ in CMB polarization data. Unlike conventional axion-induced
birefringence, where the rotation is proportional to the rapidly oscillating field and
is suppressed by averaging over the last-scattering shell, the effect considered here
arises from $\phi^2$, which tracks the dark matter energy density. We derive the
resulting polarization rotation and show that the washout is bounded by
$\beta^2\simeq3\times10^{-5}$, compared with at least $11\%$ for a linearly coupled
axion. We present a realization based on an axion-like mediator that generates an
effective $\phi^2F_{\mu\nu}\tilde F^{\mu\nu}$ interaction while keeping variations of
the fine-structure constant below $10^{-11}$, and we identify the viable parameter
space, $3\times10^{-28}\lesssim m\lesssim4\times10^{-26}$~eV, by solving the coupled
field equations numerically. The scenario predicts that the reionization contribution to the
$EB$ spectrum is unrotated, a calibration-independent signature for future CMB
polarization measurements such as LiteBIRD.
\end{abstract}

\maketitle

%% ===== sec_intro =====
\section{Introduction}
\label{sec:intro}

A rotation of the plane of linear polarization of cosmic microwave background (CMB)
photons, known as cosmic birefringence, converts $E$-mode polarization into $B$ modes
and generates the parity-odd correlations $TB$ and $EB$, which vanish in the standard
cosmological model~\cite{Carroll:1989vb,Harari:1992ea,Komatsu:2022nvu}. Using Galactic
foreground emission to separate cosmic birefringence from instrumental polarization-angle
miscalibration~\cite{Minami:2019ruj}, analyses of \textit{Planck} and WMAP data have
consistently pointed to an isotropic rotation angle around
$\beta\simeq0.3^\circ$~\cite{Minami:2020odp,Diego-Palazuelos:2022dsq,Eskilt:2022wav,Eskilt:2022cff},
while recent joint analyses incorporating ACT measurements have strengthened the
statistical significance of the hint~\cite{Diego-Palazuelos:2025act,Eskilt:2026joint}.
If confirmed, such a signal would indicate parity violation in the photon sector on
cosmological scales and point to physics beyond the standard model.

The standard framework for cosmic birefringence introduces a pseudoscalar field $\phi$
coupled to electromagnetism via the Chern--Simons term
\begin{equation}
\mathcal{L}\supset-\frac{g_{\phi\gamma}}{4}\,\phi\,F_{\mu\nu}\tilde F^{\mu\nu},
\label{eq:linear}
\end{equation}
which rotates the polarization plane by
$\beta=\tfrac12 g_{\phi\gamma}[\phi(t_0)-\phi(t_{\rm emit})]$ between emission and
observation. When $\phi$ rolls slowly today like dark energy~\cite{Carroll:1998zi},
CMB photons experience a nearly uniform rotation. By contrast, if $\phi$ is ultralight
dark matter~\cite{Hui:2016ltb}, it oscillates coherently around recombination as
$\phi\simeq\phi_0\cos(mt)$ with $\phi_0=\sqrt{2\rho_{\rm DM}}/m$, so the rotation
acquired by each photon depends on the oscillation phase at its last-scattering
event~\cite{Finelli:2008jv,Fedderke:2019ajk}. When the oscillation period becomes
shorter than the duration of recombination, averaging over the visibility function
suppresses the net polarization and reduces the observable signal. This ``washout''
effect~\cite{Fedderke:2019ajk,Sigl:2018fba} severely restricts linearly coupled
ultralight dark matter as an explanation of a $\sim0.3^\circ$
rotation~\cite{Zhang:2024wash}. To bypass it, previous proposals have modified the
scalar potential~\cite{Murai:2024yul}, invoked multiple axions~\cite{Shao:2025multi},
or allowed the axion to be sourced or shifted by other sectors such as
nucleons~\cite{Luo:2023cxo}, dark monopoles~\cite{Xiao:2026mon,Nakagawa:2021nqz}, or
dark matter in coupled dark-energy models~\cite{Barman:2025desi}. Determining whether
the origin of cosmic birefringence lies in dark energy or dark matter therefore remains
a central open question~\cite{Fujita:2020ecn,Nakatsuka:2022epj,Yin:2026dist}.

In this paper we point out that the washout comes from the linear coupling, not
from the oscillation of dark matter as such. Even when a coherent scalar field oscillates rapidly so that its
linear expectation value vanishes, its square retains a non-zero mean set by the
energy density,
\begin{equation}
\langle\phi\rangle=0,\qquad \langle\phi^2\rangle=\frac{\rho_{\rm DM}}{m^2}.
\label{eq:phi2}
\end{equation}
An effective parity-odd interaction proportional to $\phi^2F_{\mu\nu}\tilde F^{\mu\nu}$
therefore ties the polarization rotation to the dark matter energy density rather than
to an oscillating amplitude that averages out across the last-scattering shell. While
quadratic dark-matter couplings have been widely examined in the parity-even channel
$\phi^2F_{\mu\nu}F^{\mu\nu}$ in connection with variations of the fine-structure
constant~\cite{Olive:2001vz,Stadnik:2014tta,Stadnik:2015kia}, their parity-odd
counterpart and its implications for cosmic birefringence have received
comparatively less attention.

Moving to a quadratic coupling also changes the theoretical and observational
landscape in ways that must be addressed directly. First, a parity-odd operator
built from $\phi^2$ breaks CP explicitly and, in a generic effective description, can
be accompanied by a CP-even $\phi^2F_{\mu\nu}F^{\mu\nu}$ coupling that induces
variations of the fine-structure constant $\alpha$~\cite{Olive:2001vz,Stadnik:2014tta},
especially when $\phi$ is frozen at early times before oscillations begin. Realizing
$\phi^2F_{\mu\nu}\tilde F^{\mu\nu}$ through the exchange of an axion-like mediator
naturally suppresses loop-induced shifts in $\alpha$ while connecting the dark-matter
sector to the photon rotation. Second, because the resulting rotation tracks the
redshifting dark matter density rather than a late-time dark-energy field, it predicts
a distinct redshift evolution across recombination and reionization that is immune to
instrumental angle calibration~\cite{Sherwin:2021vgb,Nakatsuka:2022epj} and well
suited to upcoming low-multipole polarization observations such as
LiteBIRD~\cite{LiteBIRD:2022cnt}.

The remainder of the paper is organized as follows. Section~\ref{sec:formalism}
develops the theoretical framework for quadratic birefringence, presents its
pseudoscalar-mediator realization together with the protection of the fine-structure
constant, and derives the polarization rotation angle. Section~\ref{sec:washout}
evaluates the washout across a finite last-scattering surface and contrasts it with the
linear axion case. Section~\ref{sec:model} maps out the viable parameter space
numerically. Section~\ref{sec:phenomenology} examines the
observational signatures, with emphasis on birefringence tomography, and
Sec.~\ref{sec:conclusions} summarizes our conclusions.

%% ===== sec_formalism =====
\section{Birefringence from a quadratic coupling}
\label{sec:formalism}

We consider a real scalar field $\phi$ of mass $m$ that constitutes a fraction
$\xi\equiv\rho_\phi/\rho_{\rm DM}\le1$ of the dark matter density and couples
quadratically to electromagnetism through the effective interaction
\begin{equation}
\begin{gathered}
\mathcal{L}=\frac12(\partial\phi)^2-\frac12m^2\phi^2-\frac14F_{\mu\nu}F^{\mu\nu}
-\frac14\,\theta\,F_{\mu\nu}\tilde F^{\mu\nu},
\\
\theta\equiv c\,\phi^2 ,
\end{gathered}
\label{eq:Lquad}
\end{equation}
with $\tilde F^{\mu\nu}=\frac12\epsilon^{\mu\nu\rho\sigma}F_{\rho\sigma}$
($\epsilon^{0123}=+1$), $c\equiv\kappa/\tilde M^2$ ($\kappa=\pm1$), natural units,
metric signature $(+,-,-,-)$, and scale factor $a$. Derivations for the mediator model
are collected in Appendix~\ref{app:med}. Replacing $g_{\phi\gamma}\phi\to c\,\phi^2$
relative to Eq.~(\ref{eq:linear}) alters the discrete symmetry structure: since
$F_{\mu\nu}\tilde F^{\mu\nu}=-4\,\mathbf E\cdot\mathbf B$ is odd under P and CP
while $\phi^2$ is even regardless of the intrinsic parity of $\phi$, the effective
operator violates both P and CP. Once CP is broken in the ultraviolet completion, a
CP-even partner operator
\begin{equation}
\begin{gathered}
\mathcal L\supset-\frac{\phi^2}{4M^2}F_{\mu\nu}F^{\mu\nu},
\\
\frac{\delta\alpha}{\alpha}\simeq\frac{\phi^2}{M^2},
\end{gathered}
\label{eq:contact_even}
\end{equation}
may generically be generated, inducing cosmological variations of the fine-structure
constant~\cite{Olive:2001vz,Stadnik:2014tta}. Unlike the total-derivative
birefringence term, which acts only through $\partial_\mu\theta$, the CP-even
operator acts directly on $\phi^2$, where the early frozen value satisfies
$\phi_i^2\gg\langle\phi^2\rangle_*$ and is tightly constrained by big-bang
nucleosynthesis ($|\delta\alpha/\alpha|\lesssim10^{-2}$).

To generate $\phi^2F_{\mu\nu}\tilde F^{\mu\nu}$ while keeping $\alpha$ protected,
we introduce an axion-like pseudoscalar mediator $\chi$ coupled to the CP-even dark
matter scalar $\phi$ and to photons via
\begin{equation}
\begin{split}
\mathcal{L}={}&
\frac12(\partial\phi)^2-\frac12 m^2\phi^2
+\frac12(\partial\chi)^2-\frac12 m_\chi^2\chi^2\\
&-\mu\,\chi\,\phi^2
-\frac{g}{4}\,\chi\,F_{\mu\nu}\tilde F^{\mu\nu},
\end{split}
\label{eq:UVlagrangian}
\end{equation}
where $\mu$ has mass dimension one and $g=c_\gamma\alpha/(2\pi f)$ with axion decay
constant $f$ and anomaly coefficient $c_\gamma$. Because $\phi$ is CP even and $\chi$
is CP odd, $\mu$ is the \emph{only} CP-violating parameter in the theory.

\begin{figure}[tbp]
\centering
\begin{tikzpicture}
% (a) mediator exchange
\node[bg] (p1) at (-1.5,1.1) {};
\node[bg] (p2) at (-1.5,-1.1) {};
\node[vtx,label={[lab]below:$\mu$}] (v1) at (0,0) {};
\node[vtx,label={[lab]above:$g$}] (v2) at (2.2,0) {};
\coordinate (g1) at (3.6,1.1);
\coordinate (g2) at (3.6,-1.1);
\draw[dm] (p1) -- node[lab,above right=-1pt]{$\phi$} (v1);
\draw[dm] (p2) -- node[lab,below right=-1pt]{$\phi$} (v1);
\draw[med] (v1) -- node[lab,above]{$\chi$} (v2);
\draw[photon] (v2) -- (g1) node[lab,right]{$\gamma$};
\draw[photon] (v2) -- (g2) node[lab,right]{$\gamma$};
\node[lab] at (1.1,-1.75) {(a)};
% arrow
\draw[->,thick] (4.3,0) -- node[lab,above]{$q^2\ll m_\chi^2$} (5.9,0);
% (b) effective vertex
\node[bg] (q1) at (6.6,1.1) {};
\node[bg] (q2) at (6.6,-1.1) {};
\node[circle,fill=black!15,draw,thick,minimum size=14pt] (c) at (7.9,0) {};
\coordinate (h1) at (9.2,1.1);
\coordinate (h2) at (9.2,-1.1);
\draw[dm] (q1) -- node[lab,above right=-1pt]{$\phi$} (c);
\draw[dm] (q2) -- node[lab,below right=-1pt]{$\phi$} (c);
\draw[photon] (c) -- (h1) node[lab,right]{$\gamma$};
\draw[photon] (c) -- (h2) node[lab,right]{$\gamma$};
\node[lab] at (7.9,-1.75) {(b)\quad $c=-\dfrac{g\mu}{m_\chi^2}$};

\end{tikzpicture}
\caption{(a) Tree-level exchange of the mediator $\chi$ between the dark matter
background and two photons. The crossed circles denote the coherent dark matter field.
(b) For momenta $q^2\ll m_\chi^2$ the exchange reduces to the contact operator
$\phi^2F_{\mu\nu}\tilde F^{\mu\nu}$ with coefficient $c=-g\mu/m_\chi^2$,
Eq.~(\ref{eq:thetaDC}).}
\label{fig:vertex}
\end{figure}
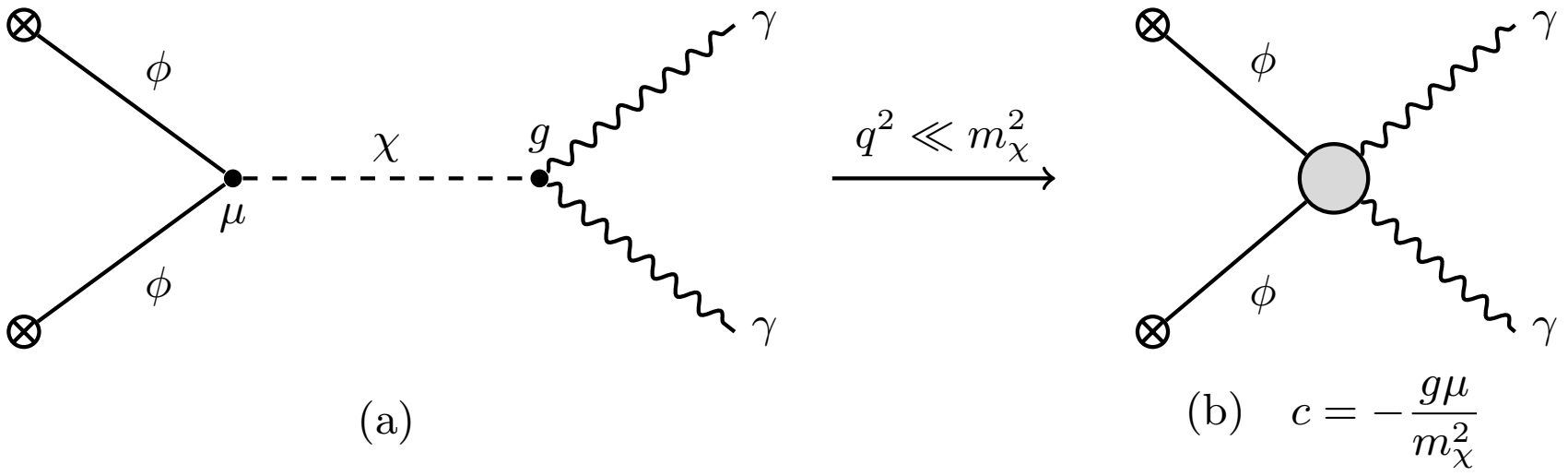

\begin{figure}[tbp]
\centering
\begin{tikzpicture}
% (a) tree-level CP-odd operator
\node[bg] (p1) at (-1.4,1.0) {};
\node[bg] (p2) at (-1.4,-1.0) {};
\node[vtx,label={[lab]below:$\mu$}] (v1) at (0,0) {};
\node[vtx,label={[lab]above:$g$}] (v2) at (1.9,0) {};
\draw[dm] (p1) -- node[lab,above right=-1pt]{$\phi$} (v1);
\draw[dm] (p2) -- node[lab,below right=-1pt]{$\phi$} (v1);
\draw[med] (v1) -- node[lab,above]{$\chi$} (v2);
\draw[photon] (v2) -- (3.2,1.0) node[lab,right]{$\gamma$};
\draw[photon] (v2) -- (3.2,-1.0) node[lab,right]{$\gamma$};
\node[lab,align=center] at (0.9,-2.0) {(a) $\phi^2F\tilde F$: \ $C_{\rm odd}\propto g\mu$};
% (b) one-loop CP-even operator
\begin{scope}[xshift=6.6cm]
\node[vtx,label={[lab]left:$\mu$}] (a) at (0,1) {};
\node[vtx,label={[lab]left:$\mu$}] (b) at (0,-1) {};
\node[vtx,label={[lab]above:$g$}] (c) at (2,1) {};
\node[vtx,label={[lab]below:$g$}] (d) at (2,-1) {};
\node[bg] (e1) at (-1.3,1.8) {};
\node[bg] (e2) at (-1.3,-1.8) {};
\draw[dm] (e1) -- node[lab,above]{$\phi$} (a);
\draw[dm] (e2) -- node[lab,below]{$\phi$} (b);
\draw[dm] (a) -- node[lab,left]{$\phi$} (b);
\draw[med] (a) -- node[lab,above]{$\chi$} (c);
\draw[med] (b) -- node[lab,below]{$\chi$} (d);
\draw[photon] (c) -- node[lab,right=2pt]{$\gamma$} (d);
\draw[photon] (c) -- (3.3,1.8) node[lab,right]{$\gamma$};
\draw[photon] (d) -- (3.3,-1.8) node[lab,right]{$\gamma$};
\node[lab,align=center] at (1,-2.6) {(b) $\phi^2F^2$: \ $C_{\rm even}\propto \dfrac{g^2\mu^2}{16\pi^2}$};
\end{scope}
\end{tikzpicture}
\caption{Leading contributions to the parity-odd and parity-even operators. (a) The
CP-odd operator $\phi^2F\tilde F$ arises at tree level with one insertion of the
CP-violating coupling $\mu$ and one photon vertex, $C_{\rm odd}\propto g\mu$.
(b) The CP-even operator $\phi^2F^2$, which changes the fine-structure constant,
requires two insertions of $\mu$ and two photon vertices and first appears at one loop,
$C_{\rm even}\propto g^2\mu^2/16\pi^2$. The loop contains one $\phi$, two $\chi$ and
one photon propagator (Appendix~\ref{app:med:alpha}).}
\label{fig:loop}
\end{figure}
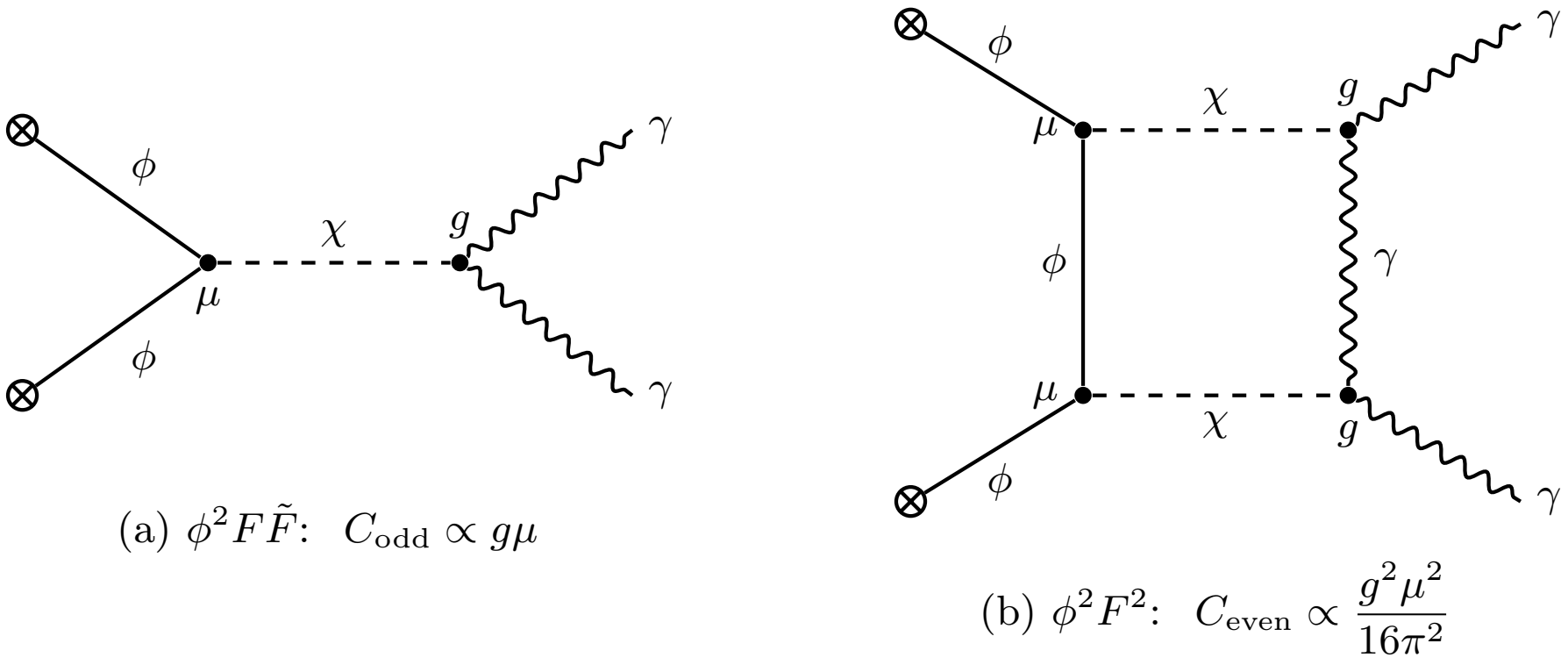

The diagrammatic structure in Figs.~\ref{fig:vertex} and~\ref{fig:loop} makes the
hierarchy between the CP-odd and CP-even operators transparent. Because $\mu\chi\phi^2$
is the sole CP-odd vertex and $\chi F\tilde F$ is P odd, any diagram with $N_\mu$
insertions of $\mu$ carries CP parity $(-1)^{N_\mu}$, while a P-even photon operator
such as $F_{\mu\nu}F^{\mu\nu}$ requires an even number $N_g$ of photon vertices
(Appendix~\ref{app:med:alpha}). As shown in Fig.~\ref{fig:vertex}(a) and
Fig.~\ref{fig:loop}(a), tree-level $\chi$ exchange with $N_\mu=N_g=1$ directly
produces the parity-odd operator $\phi^2F_{\mu\nu}\tilde F^{\mu\nu}$ with coefficient
$C_{\rm odd}\propto g\mu$. By contrast, $\phi^2F_{\mu\nu}F^{\mu\nu}$ is forbidden at
tree level and requires at least $N_\mu\ge2$ and $N_g\ge2$, appearing first at one
loop via Fig.~\ref{fig:loop}(b) with $C_{\rm even}\propto g^2\mu^2/(16\pi^2)$
(see Appendix~\ref{app:med:alpha} for an ultraviolet picture).

In a flat FRW background, the homogeneous fields satisfy
\begin{equation}
\begin{gathered}
\ddot\phi+3H\dot\phi+\left(m^2+2\mu\chi\right)\phi=0,
\\
\ddot\chi+3H\dot\chi+m_\chi^2\chi=-\mu\,\phi^2,
\end{gathered}
\label{eq:eom_coupled}
\end{equation}
with negligible back-reaction from the CMB because it carries no net
$\mathbf E\cdot\mathbf B$. While $m\ll H$, Hubble friction freezes $\phi$ at its
initial value $\phi_i$; once $m\gtrsim H$ it oscillates, and for $m\gg H$ (with small
back-reaction $2|\mu\chi|\ll m^2$) it behaves as pressureless
matter~\cite{Hui:2016ltb},
\begin{equation}
\begin{gathered}
\phi(t)=\phi_0(t)\cos(mt+\delta),
\\
\phi_0\propto a^{-3/2},
\\
\rho_\phi=\frac12m^2\phi_0^2\propto a^{-3}.
\end{gathered}
\label{eq:phisol}
\end{equation}
Squaring $\phi$ decomposes the source into a non-oscillating (DC) piece and a piece
oscillating at frequency $2m$ (AC),
\begin{equation}
\phi^2=\underbrace{\frac{\rho_\phi}{m^2}}_{\rm DC}
+\underbrace{\frac{\rho_\phi}{m^2}\cos(2mt+2\delta)}_{\rm AC}.
\label{eq:dcac}
\end{equation}
For $m_\chi\gg H$, the mediator tracks this source as (Appendix~\ref{app:med:track})
\begin{equation}
\chi\simeq-\frac{\mu\,\rho_\phi}{m^2m_\chi^2}
\left[1+\frac{\cos(2mt+2\delta)}{1-4m^2/m_\chi^2}\right].
\label{eq:chi_track}
\end{equation}
Away from the resonance at $m_\chi=2m$ and for $m_\chi\gg2m$, we have
$\chi\simeq-\mu\phi^2/m_\chi^2$, and integrating out $\chi$ yields the effective
Lagrangian [Fig.~\ref{fig:vertex}(b)]
\begin{equation}
\begin{split}
\mathcal{L}_{\rm eff}={}&\frac{g\mu}{4m_\chi^2}\,\phi^2F_{\mu\nu}\tilde F^{\mu\nu}
-\frac12m^2\phi^2+\frac{\mu^2}{2m_\chi^2}\,\phi^4\\
&+\frac{g^2}{32\,m_\chi^2}\left(F_{\mu\nu}\tilde F^{\mu\nu}\right)^2 .
\end{split}
\label{eq:Leff_model}
\end{equation}
Identifying $\theta=g\chi=c\,\phi^2$ gives
\begin{equation}
\begin{gathered}
c=-\frac{g\mu}{m_\chi^2},
\\
\theta=\theta_{\rm DC}\left[1+\cos(2mt+2\delta)\right],
\\
\theta_{\rm DC}(z)=\frac{c\,\rho_\phi(z)}{m^2}\propto(1+z)^3 ,
\end{gathered}
\label{eq:thetaDC}
\end{equation}
while the attractive $\phi^4$ term bounds the mediator mass (Sec.~\ref{sec:model}) and the
$(F\tilde F)^2$ term, suppressed by $m_\chi^{-2}$, is negligible for CMB photons. Unlike the linear axion case, where
$\langle\phi\rangle=0$ and the amplitude falls only as $(1+z)^{3/2}$, here
$\theta_{\rm DC}$ varies smoothly as the dark matter density while the AC term has
the same instantaneous amplitude as the DC contribution, but its effect on the
observed birefringence is suppressed by averaging over the finite width of the
visibility function (Sec.~\ref{sec:washout}).

At one loop [Fig.~\ref{fig:loop}(b)], the ultraviolet-convergent integral gives
\begin{equation}
\frac{C_{\rm even}}{C_{\rm odd}}\simeq\frac{g\mu}{4\pi^2}\sim10^{-100}
\label{eq:ratio_loop}
\end{equation}
at the benchmark point of Sec.~\ref{sec:model}; even if heavy physics at a cutoff
$\Lambda\sim f$ adds two powers of $\Lambda/m_\chi$, the ratio remains below
$10^{-14}$. Before the onset of oscillations, $\phi^2$ is frozen at a value
$R_f\equiv\phi_i^2/\langle\phi^2\rangle_*\lesssim10^5$ times larger than at last
scattering, yielding $|\delta\alpha/\alpha|=2|\beta|R_f\,C_{\rm even}/C_{\rm odd}
\lesssim10^{-11}$, well below the nucleosynthesis bound ($|\delta\alpha/\alpha|\lesssim10^{-2}$).
Outside the mediator sector, a Planck-suppressed operator $c_{\rm Pl}\phi^2F^2/M_{\rm Pl}^2$
gives $|\delta\alpha/\alpha|\lesssim5\times10^{-5}$ for loop-induced
$c_{\rm Pl}\sim\alpha/4\pi$, and even $c_{\rm Pl}\sim1$ is allowed for
$\xi\lesssim0.01$ (Appendix~\ref{app:med:alpha}), assuming no tree-level Higgs portal
$\phi^2|H|^2$.

To compute the polarization rotation of photons propagating in this background, we
work in conformal time, $ds^2=a^2(\eta)(d\eta^2-d\mathbf x^2)$. Because the Maxwell
kinetic term is conformally invariant and
$\sqrt{-g}\,\theta F_{\mu\nu}\tilde F^{\mu\nu}=
\frac12\theta\,\epsilon^{\mu\nu\rho\sigma}F_{\mu\nu}F_{\rho\sigma}$ is independent of
the metric, photons obey the flat-space equations with a time-dependent
$\theta(\eta)$ and redshifted physical frequency $\omega_{\rm phys}=k/a$:
\begin{equation}
\begin{gathered}
\partial_\mu F^{\mu\nu}=-(\partial_\mu\theta)\,\tilde F^{\mu\nu},
\\
\partial_\mu\tilde F^{\mu\nu}=0 ,
\end{gathered}
\label{eq:maxwell}
\end{equation}
or equivalently
\begin{equation}
\begin{gathered}
\nabla\cdot\mathbf E=-\nabla\theta\cdot\mathbf B,
\\
\nabla\times\mathbf B-\partial_\eta\mathbf E=\theta'\,\mathbf B-\nabla\theta\times\mathbf E,
\end{gathered}
\label{eq:maxwellEB}
\end{equation}
with the homogeneous Maxwell equations unchanged. Because $F_{\mu\nu}\tilde F^{\mu\nu}$
is a total derivative, only derivatives of $\theta$ enter, and a frozen field produces
no rotation. For an isotropic background $\theta=\theta(\eta)$ in radiation gauge, the
vector potential obeys
\begin{equation}
\mathbf A''-\nabla^2\mathbf A-\theta'\,\nabla\times\mathbf A=0 .
\label{eq:wave}
\end{equation}
Projecting onto circular-polarization eigenstates $\mathbf e_\pm=(\hat{\mathbf x}\pm
i\hat{\mathbf y})/\sqrt2$ for $\mathbf k=k\hat{\mathbf z}$ decouples the two
helicities,
\begin{equation}
\begin{gathered}
A_\pm''+\omega_\pm^2A_\pm=0,
\\
\omega_\pm^2=k^2\mp k\,\theta' ,
\\
\omega_\pm\simeq k\mp\frac{\theta'}{2},
\end{gathered}
\label{eq:helicity}
\end{equation}
with a $k$-independent frequency shift. Both the expansion of $\omega_\pm$ and the WKB
solution are controlled by $\theta'/k=\dot\theta/\omega_{\rm phys}$. At recombination
the DC part gives $\theta'/k\sim10^{-30}$ and the AC part, with
$\dot\theta\sim2m\theta$, gives $\theta'/k\lesssim10^{-27}$ across the mass window, so
both approximations are extremely accurate and no circular polarization is generated.

Integrating $\omega_\pm$ from emission at $\eta_e$ to observation at $\eta_o$ gives
phases $k(\eta_o-\eta_e)\mp\frac12[\theta(\eta_o)-\theta(\eta_e)]$. A linearly
polarized wave remains linearly polarized with its polarization plane rotated
by~\cite{Carroll:1989vb,Harari:1992ea}
\begin{equation}
\begin{gathered}
\beta=\frac12\left[\theta(\eta_o)-\theta(\eta_e)\right],
\\
(Q\pm iU)_{\rm obs}=e^{\mp2i\beta}(Q\pm iU)_{\rm emit},
\end{gathered}
\label{eq:beta_gen}
\end{equation}
up to a sign convention absorbed into $\kappa$. The rotation is frequency
independent (unlike $\nu^{-2}$ Faraday rotation, and consistent with current
data~\cite{Eskilt:2022wav}), generates no circular polarization, and depends only on
the endpoint values of $\theta$. For cosmological sources with $z\gg1$, keeping
the DC contribution at redshift $z$ gives
\begin{equation}
\beta(z)=-\frac{c\,\rho_\phi(z)}{2m^2}\left[1-(1+z)^{-3}\right]
\simeq-\frac{c\,\xi\,\rho_{\rm DM}(z)}{2m^2}.
\label{eq:betaz_gen}
\end{equation}
At recombination ($z_*=1090$), the late-time term is suppressed by
$(1+z_*)^{-3}\simeq8\times10^{-10}$, so the rotation is set by the dark matter
density at last scattering rather than late-time rolling, and scales as
$\beta(z)\propto(1+z)^3$ (Sec.~\ref{sec:phenomenology}). Using
$\Omega_ch^2=0.120$, which gives $\rho_{\rm DM}(z_*)=1.26\times10^{-2}\,{\rm eV}^4$,
a reference rotation $|\beta|=0.3^\circ$ fixes the effective scale $\tilde M$ and the
mediator trilinear coupling $\mu$ via
\begin{equation}
\begin{gathered}
\tilde M=\frac{1}{m}\sqrt{\frac{\xi\,\rho_{\rm DM}(z_*)}{2|\beta|}}
\simeq1.1\times10^{18}\,{\rm GeV}
\left(\frac{10^{-27}\,{\rm eV}}{m}\right)\sqrt{\xi},
\\
|\mu|=\frac{2|\beta|\,m^2m_\chi^2}{g\,\rho_\phi(z_*)},
\qquad
|\theta_{\rm DC}(z_*)|=2|\beta|\simeq1.0\times10^{-2},
\end{gathered}
\label{eq:Mtilde}
\end{equation}
ensuring $\theta_*\ll1$. At the light end of the window the effective scale
$\tilde M$ is close to the reduced Planck mass. When $m$ is
within an order of magnitude of $H_*\simeq3\times10^{-29}$~eV, the field is only
partially oscillating at last scattering and $\langle\phi^2\rangle$ departs from
$\rho_\phi/m^2$, a regime analyzed numerically in Sec.~\ref{sec:model}. Likewise,
spatial density fluctuations $\delta_\phi(\hat{\mathbf n},z_*)$ induce an
anisotropic rotation $\delta\beta(\hat{\mathbf n})/\beta\simeq
\delta_\phi(\hat{\mathbf n},z_*)$ via Eq.~(\ref{eq:maxwellEB}); a quantitative
treatment, which must include the Jeans-scale suppression of ultralight-field
perturbations, is left for future work.

%% ===== sec_washout =====
\section{Finite last-scattering shell and washout}
\label{sec:washout}

Section~\ref{sec:formalism} treated the CMB as emitted at a single instant. In reality,
photons are last scattered over a window of width $\Delta t\sim10^5$~yr, and the
oscillating part of $\theta$ spreads their rotation angles. In this section we quantify
the resulting washout for the quadratic coupling and compare it with the linear case.
Derivations are given in Appendix~\ref{app:wash}.

Let $g(\eta)=-\tau'e^{-\tau}$ be the visibility function, normalized to
$\int g\,d\eta=1$, where $\tau$ is the Thomson optical depth. Assuming that the
intrinsic polarization $P_{\rm src}\equiv(Q+iU)_{\rm src}$ produced by Thomson
scattering does not vary across the recombination window, a contribution emitted at
$\eta$ arrives multiplied by $e^{-i[\theta(\eta_0)-\theta(\eta)]}$
[Eq.~(\ref{eq:beta_gen})]. Summing over emission times gives
\begin{equation}
\begin{gathered}
P_{\rm obs}=P_{\rm src}\,e^{-i\theta(\eta_0)}\,\mathcal W,
\\
\mathcal W\equiv\int d\eta\,g(\eta)\,e^{i\theta(\eta)}\equiv W\,e^{i\theta_{\rm eff}} .
\end{gathered}
\label{eq:Wdef}
\end{equation}
The observed rotation angle and the washout factor are therefore
\begin{equation}
\begin{gathered}
\beta=\frac12\left[\theta(\eta_0)-\theta_{\rm eff}\right],
\\
1-W,\quad W=|\mathcal W|\le1 .
\end{gathered}
\label{eq:betaW}
\end{equation}
Since $E_{\rm obs}+iB_{\rm obs}=We^{-2i\beta}(E+iB)$, the washout suppresses
$C_\ell^{EE}$ and $C_\ell^{EB}$ by $W^2$ and $C_\ell^{TE}$ and $C_\ell^{TB}$ by $W$,
while mixing $E$ and $B$ as in Eq.~(\ref{eq:beta_gen}).

Across the window $\rho_\phi\propto(1+z)^3$ changes by only a few percent, so we set
$\theta_{\rm DC}\simeq\theta_*\equiv\theta_{\rm DC}(z_*)$, and from
Eq.~(\ref{eq:thetaDC}) write $e^{i\theta(t)}=e^{i\theta_*}\,e^{i\theta_*\cos\varphi(t)}$
with $\varphi(t)\equiv2mt+2\delta$. Expanding $e^{ix\cos\varphi}=\sum_ni^nJ_n(x)e^{in\varphi}$
via the Jacobi--Anger identity and approximating the visibility by a Gaussian in
cosmic time of width $\sigma_t$ ($\int g\,e^{i\omega t}dt=e^{i\omega t_*}e^{-\omega^2\sigma_t^2/2}$)
yields
\begin{equation}
\begin{gathered}
\mathcal W=e^{i\theta_*}\sum_{n=-\infty}^{\infty}i^n J_n(\theta_*)\,e^{in\varphi_*}\,D^{\,n^2},
\\
D\equiv e^{-2m^2\sigma_t^2},
\\
\varphi_*\equiv2mt_*+2\delta .
\end{gathered}
\label{eq:Wexact}
\end{equation}
Here $\sigma_t=\sigma_z/[(1+z_*)H(z_*)]\simeq4.6\times10^4$~yr for a redshift width
$\sigma_z\simeq80$. Since $\theta_*\simeq10^{-2}$, keeping $n=0,\pm1,\pm2$ gives to
second order in $\theta_*$:
\begin{equation}
\begin{gathered}
|\beta|\simeq\frac{\theta_*}{2}\left[1+D\cos\varphi_*\right],
\\
1-W\simeq\frac{\theta_*^2}{4}\left[1+D^4\cos2\varphi_*-2D^2\cos^2\varphi_*\right].
\end{gathered}
\label{eq:Wsecond}
\end{equation}
For fast oscillations ($m\sigma_t\gg1$, i.e. $m\gtrsim10^{-27}$~eV), $D\to0$,
$|\beta|=\theta_*/2$, and $1-W=1-J_0(\theta_*)\simeq\beta^2$. For slow oscillations
($m\sigma_t\lesssim1$, transitioning around $m\simeq(2\sigma_t)^{-1}\approx2\times10^{-28}$~eV),
the observed angle depends on the phase at last scattering and spans
$\frac{\theta_*}{2}(1-D)\le|\beta|\le\frac{\theta_*}{2}(1+D)$. Because the bracket
in Eq.~(\ref{eq:Wsecond}) never exceeds unity, we obtain for every mass
\begin{equation}
1-W\le\frac{\theta_*^2}{4}\simeq\beta^2\approx3\times10^{-5}
\qquad(\beta=0.3^\circ).
\label{eq:wbound}
\end{equation}
Physically, the oscillating part of $\theta$ has the same instantaneous amplitude as
the DC part, $\theta_*\approx2\beta$, so the spread of rotation angles is at most
comparable to the rotation itself, and coherence loss is quadratic in that spread.
Moreover, writing $\theta=\bar\theta+\delta\theta$ around the visibility-weighted
mean $\bar\theta$ and using $\cos x\ge1-x^2/2$ shows that for any visibility profile,
\begin{equation}
W\ge\int g\cos\delta\theta\,d\eta\ge1-\frac12{\rm Var}(\theta),
\label{eq:Wvar}
\end{equation}
which implies $1-W\le2\beta^2$ in general (and $\le\beta^2$ whenever many cycles fit
within the visibility width). Corrections from variation of $\rho_\phi$ across the
shell, the field at the observer, and primordial mediator misalignment add at most
a few times $10^{-6}$ (Appendix~\ref{app:wash:corr}).

\begin{figure}[tbp]
\centering
\includegraphics[width=0.6\textwidth]{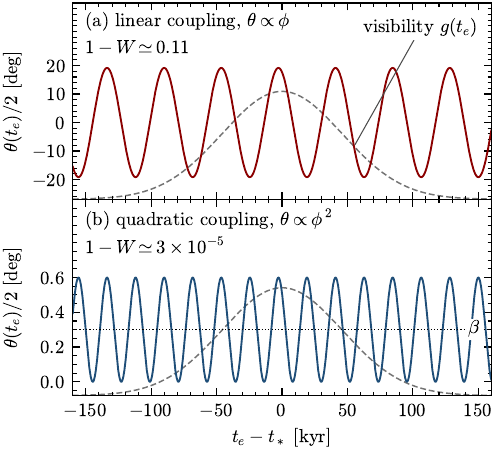}
\caption{Rotation angle $\theta(t_e)/2$ acquired by a photon last scattered at time
$t_e$, for $m=3\times10^{-27}$~eV and the same observed rotation $\beta=0.3^\circ$. The
dashed curve is the visibility function, in arbitrary units. (a) Linear coupling, $\theta\propto\phi$; the
angles spread over $\pm19^\circ$ and the polarization is reduced by $11\%$. (b) Quadratic
coupling, $\theta\propto\phi^2$; the angles stay between $0$ and $2\beta$ and
the washout is $3\times10^{-5}$.}
\label{fig:washout}
\end{figure}

By contrast, for the linear coupling $\theta=g_{\phi\gamma}\phi_0\cos(mt+\delta)$,
there is no DC term, and for $m\sigma_t\gg1$ we have
\begin{equation}
\begin{gathered}
\mathcal W=J_0(g_{\phi\gamma}\phi_{0*}),
\\
\theta_{\rm eff}=0,
\\
\beta=\frac12g_{\phi\gamma}\phi(\eta_0).
\end{gathered}
\label{eq:Wlinear}
\end{equation}
Because the rotation is set today while washout is set at recombination, their ratio
is governed by the density ratio. Even with maximal Galactic clustering
($\rho_{\rm loc}=0.4$~GeV\,cm$^{-3}$, $\phi_{0*}/\phi_{0,\rm loc}
=(\rho_*/\rho_{\rm loc})^{1/2}\approx64$), $|\beta|=0.3^\circ$ requires
$g_{\phi\gamma}\phi_{0*}\simeq0.67$ and thus $1-W=1-J_0(0.67)\approx11\%$; without
clustering ($m\lesssim10^{-25}$~eV), the ratio is $(1+z_*)^{3/2}\approx3.6\times10^4$
and polarization is erased entirely. Figure~\ref{fig:washout} illustrates this
contrast at $m=3\times10^{-27}$~eV for $\beta=0.3^\circ$: the quadratic coupling
keeps the washout more than two orders of magnitude below the current \textit{Planck}
bound $1-W\lesssim6\times10^{-3}$~\cite{Zhang:2024wash} without potential tuning,
unlike linear scenarios or potential/multi-axion modifications~\cite{Murai:2024yul,Shao:2025multi}.

%% ===== sec_model =====
\section{Viable parameter space}
\label{sec:model}

The bound of Sec.~\ref{sec:washout} assumes that the mediator follows its source
and that the dark matter behaves as a free field. Both assumptions restrict the
mediator mass. In this section we determine the viable parameter window in the $(m,m_\chi)$ plane from the cosmological
dynamics of the coupled system. Derivations and numerical details are given in
Appendices~\ref{app:med} and~\ref{app:num}.

Two dynamical effects bound the mediator mass $m_\chi$ from above and below. First,
the attractive quartic self-interaction in Eq.~(\ref{eq:Leff_model}) shifts the
effective dark matter mass squared to $m^2-2\mu^2\phi^2/m_\chi^2$. With $|\mu|$
fixed by Eq.~(\ref{eq:Mtilde}), $|\mu|\propto m_\chi^2$, so the relative shift grows
as $m_\chi^2$ and peaks during the frozen epoch where
$\phi_i^2=R_f\langle\phi^2\rangle_*$. Requiring this shift to remain below $m^2/3$
imposes the upper bound (Appendix~\ref{app:med:self})
\begin{equation}
m_\chi\le\frac{g\sqrt{\rho_\phi(z_*)}}{2\sqrt6\,|\beta|\sqrt{R_f}} .
\label{eq:mamax}
\end{equation}
Second, because $m_\chi>m$, the mediator unfreezes while its source $\mu\phi_i^2$ is
still nearly constant, overshooting its tracking value and retaining a free
oscillation whose amplitude redshifts only as $a^{-3/2}$, whereas the tracking
solution falls as $a^{-3}$ once $\phi$ oscillates (Appendix~\ref{app:med:free}). This
free oscillation acts like a linearly coupled axion and induces washout. Requiring
$1-W<1\%$ forces the mediator to begin oscillating sufficiently earlier than $\phi$,
setting a lower bound on $m_\chi$, while $m_\chi\ge5m$ keeps the system safely away
from the parametric resonance at $m_\chi=2m$.

Because both boundaries depend sensitively on the onset of oscillations, we solve
the coupled equations~(\ref{eq:eom_coupled}) numerically across radiation, matter,
and $\Lambda$ domination without any onset approximation, evaluating the full washout
integral over a Gaussian visibility including the AC part of $\phi^2$, the free
mediator oscillation, and the variation of $\rho_\phi$ across the last-scattering
shell (Appendix~\ref{app:num}). Setting $g=6\times10^{-13}$~GeV$^{-1}$, near X-ray
bounds from galaxy clusters~\cite{Reynolds:2019uqt,SiskReynes:2021}, and considering
small dark matter fractions $\xi\lesssim{\rm few}\,\%$ consistent with CMB and
large-scale structure limits for ultralight scalars~\cite{Rogers:2023ula,Lague:2021frh},
we obtain the allowed parameter edges listed in Table~\ref{tab:window} of
Appendix~\ref{app:num}. The viable dark matter mass window is
\begin{equation}
3\times10^{-28}\lesssim m\lesssim4\times10^{-26}~{\rm eV},
\label{eq:window}
\end{equation}
with $m_\chi$ bounded below by a curve rising from $5m$ to $\sim70m$ and above by a
limit reaching $\sim10^{-22}$~eV at the light end. The upper edge scales slowly with
the dark matter fraction as $m_{\max}\propto(\xi^{1/2}g)^{0.36}$, giving
$m_{\max}=3.9\times10^{-26}$~eV for $\xi=0.1$, $2.6\times10^{-26}$~eV for $\xi=0.01$,
and $1.1\times10^{-26}$~eV for $\xi=10^{-4}$; because $\beta$ fixes only the product
$g\mu\rho_\phi$, the window remains open down to small fractions that easily evade
small-scale structure bounds. At our benchmark point ($m=10^{-26}$~eV,
$m_\chi=6.5\times10^{-25}$~eV, $\xi=0.01$), the self-interaction shift is $3.5\%$ of
$m^2$ and the washout is $1.3\times10^{-3}$, roughly five times below the current
\textit{Planck} bound~\cite{Zhang:2024wash}. At the light end ($m\lesssim10^{-27}$~eV),
only a few oscillation cycles occur across recombination, so the observed rotation
depends on the oscillation phase and varies by a factor between $0.58$ and $1.42$
relative to the DC value at $m=3\times10^{-28}$~eV. In terms of the dimensionless
parameter $\epsilon\equiv\mu f/m^2$,
\begin{equation}
\begin{split}
\epsilon={}&\frac{2|\beta|\,m_\chi^2f}{g\,\rho_\phi(z_*)}\\
\approx{}&10^{-7}\left(\frac{m_\chi}{6.5\times10^{-25}~{\rm eV}}\right)^2\\
&\times\frac{0.01}{\xi}
\left(\frac{6\times10^{-13}~{\rm GeV}^{-1}}{g}\right)^2 ,
\end{split}
\label{eq:eps}
\end{equation}
which is independent of $m$ and satisfies $\epsilon\lesssim3\times10^{-3}$ across
the entire window; because $\mu$ is the sole CP-violating parameter, small $\epsilon$
is technically natural under radiative corrections.

A consistency relation that holds for any dark-matter-sourced birefringent axion is
derived in Appendix~\ref{app:cons}.

%% ===== sec_pheno =====
\section{Phenomenological implications}
\label{sec:phenomenology}

Because $\theta_{\rm DC}$ follows the dark-matter energy density,
Eq.~(\ref{eq:betaz_gen}) fixes the redshift dependence of the rotation,
\begin{equation}
\beta(z)=\beta\left(\frac{1+z}{1+z_*}\right)^3,
\label{eq:tomo}
\end{equation}
where $\beta$ denotes the rotation of photons last scattered at recombination
($z_*=1090$). Photons scattered during reionization are therefore rotated much
less. For $z_{\rm rei}\simeq6$--$10$,
\begin{equation}
\frac{\beta_{\rm rei}}{\beta}=\left(\frac{1+z_{\rm rei}}{1+z_*}\right)^3
\simeq(3\text{--}10)\times10^{-7},
\label{eq:betarei}
\end{equation}
i.e.\ $|\beta_{\rm rei}|\sim10^{-9}$~rad for $\beta\simeq0.3^\circ$, independently
of $m$, $m_\chi$, $g$ and $\xi$. The polarization generated during reionization is
thus essentially unrotated. This differs qualitatively from dark-energy-like
birefringence, for which $\beta_{\rm rei}\simeq\beta$, and from linearly coupled
dark matter, whose rotation oscillates with an envelope $\propto(1+z)^{3/2}$, so
that $|\beta_{\rm rei}/\beta|\lesssim7\times10^{-4}$. Moreover, since the field at
the observer is negligible (Appendix~\ref{app:wash:corr}), the model predicts no
oscillating birefringence today, unlike linearly coupled axion dark matter.

A common instrumental miscalibration $\alpha_{\rm inst}$ shifts both angles
equally, so the difference $\beta-\beta_{\rm rei}$ is independent of the
polarization-angle calibration~\cite{Sherwin:2021vgb,Nakatsuka:2022epj}. The
suppression of the reionization-era rotation therefore provides a clean target for
low-multipole polarization measurements such as LiteBIRD~\cite{LiteBIRD:2022cnt};
current constraints on $\beta_{\rm rei}$ are still weak~\cite{DiegoPalazuelos:2023reio}.
A detailed study of the resulting $EB$ and $TB$ spectra and of the sensitivity of
future surveys is left for future work.

%% ===== sec_conclusions =====
\section{Conclusions}
\label{sec:conclusions}

The hint of an isotropic rotation, $\beta\simeq0.3^\circ$, of the CMB polarization has
renewed interest in parity-violating interactions between photons and cosmological
fields. Ultralight dark matter provides a particularly attractive framework, but in the
conventional linearly coupled scenario the rapid oscillation of the field during
recombination leads to substantial washout of the polarization signal. In this work we
have shown that this suppression is not a generic consequence of oscillating dark matter
itself, but rather of the linear structure of the interaction.

The central observation is that, although the oscillation average of the field
vanishes, $\langle\phi\rangle=0$, its quadratic expectation value remains nonzero,
$\langle\phi^2\rangle=\rho_\phi/m^2$. An effective interaction of the form
$\phi^2F_{\mu\nu}\tilde F^{\mu\nu}$ therefore generates cosmic birefringence that
tracks the dark-matter energy density instead of the oscillating field amplitude. This
results in an achromatic polarization rotation determined primarily by the dark-matter
density at last scattering. A pseudoscalar-mediator realization produces the required
parity-odd operator at tree level while keeping the CP-even operator
$\phi^2F_{\mu\nu}F^{\mu\nu}$ loop suppressed, thereby protecting the fine-structure
constant from observable variations.

A key result of the analysis is that the oscillatory component of $\phi^2$ cannot
induce a spread of rotation angles larger than the rotation itself. Consequently, the
washout remains bounded by $1-W\le\beta^2$, corresponding to
$1-W\lesssim3\times10^{-5}$ for the birefringence angle suggested by current
observations. This should be compared with a suppression of at least $\sim10\%$ for
linearly coupled ultralight dark matter. Solving the coupled cosmological evolution
numerically, we identified the region of parameter space,
$3\times10^{-28}\lesssim m\lesssim4\times10^{-26}\,\mathrm{eV}$, for which the observed
rotation can be reproduced while maintaining washout below the percent level.

The framework also leads to a distinctive redshift dependence. Because the dominant
contribution scales with the dark-matter density, the birefringence angle evolves as
$\beta(z)\propto(1+z)^3$. As a consequence, polarization generated during reionization
is predicted to remain essentially unrotated, $\beta_{\rm rei}/\beta\sim10^{-6}$,
independently of the microscopic model parameters. The difference between the
recombination and reionization rotation angles therefore provides a calibration-free
observable capable of distinguishing quadratic dark-matter birefringence from both
dark-energy-like scenarios and conventional linearly coupled dark matter.

Several directions remain open. A dedicated analysis of the polarization spectra and
their detectability with future CMB observations would allow the tomographic signature
identified here to be quantified more precisely. Likewise, anisotropic birefringence
generated by dark-matter density fluctuations and its correlation with primary CMB
anisotropies deserve a separate investigation. Finally, although we have focused on a
minimal pseudoscalar mediator, alternative ultraviolet completions may lead to
additional connections between cosmic birefringence and other cosmological or
astrophysical observables.

If the isotropic birefringence signal is confirmed, its redshift dependence may reveal
whether the field responsible is associated with dark energy or dark matter. In the
scenario developed here, that distinction is encoded in the largest angular scales of
the CMB: the reionization polarization should remain essentially unrotated, even when
the recombination signal exhibits an observable birefringence.

\begin{acknowledgments}
The author conceived the project, chose the approach, and checked all derivations and
results.  AI was used as an assistant.
\end{acknowledgments}

\appendix
%% ===== app_rotation =====
\section{Washout: derivations}
\label{app:wash}

\subsection{Closed form and expansion}
\label{app:wash:closed}

We use two standard results: the Jacobi--Anger expansion
$e^{ix\cos\varphi}=\sum_n i^nJ_n(x)e^{in\varphi}$, with $J_0\simeq1-x^2/4$,
$J_{\pm1}\simeq\pm x/2$ and $J_{\pm2}\simeq x^2/8$ for small $x$, and the Gaussian
average $\int g\,e^{i\omega t}dt=e^{i\omega t_*}e^{-\omega^2\sigma_t^2/2}$. Inserting
the first with $x=\theta_*$ into Eq.~(\ref{eq:Wdef}) and using the second with
$\omega=2nm$ gives Eq.~(\ref{eq:Wexact}). Keeping $n=0,\pm1,\pm2$:
\begin{itemize}
\item $n=0$: $J_0(\theta_*)=1-\theta_*^2/4$;
\item $n=\pm1$: $iJ_1De^{i\varphi_*}+i^{-1}J_{-1}De^{-i\varphi_*}=2iJ_1D\cos\varphi_*
\simeq i\theta_*D\cos\varphi_*$;
\item $n=\pm2$: $i^2J_2D^4(e^{2i\varphi_*}+e^{-2i\varphi_*})\simeq
-\frac{\theta_*^2}{4}D^4\cos2\varphi_*$.
\end{itemize}
Hence
\begin{equation}
\mathcal W\simeq e^{i\theta_*}\left[1+i\theta_*D\cos\varphi_*
-\frac{\theta_*^2}{4}\left(1+D^4\cos2\varphi_*\right)\right].
\end{equation}
To first order the bracket is $e^{i\theta_*D\cos\varphi_*}$, so
$\theta_{\rm eff}=\theta_*(1+D\cos\varphi_*)$, which gives the first of
Eqs.~(\ref{eq:Wsecond}). For the modulus, $|1+x+iy|\simeq1+x+y^2/2$ with
$x=-\frac{\theta_*^2}{4}(1+D^4\cos2\varphi_*)$ and $y=\theta_*D\cos\varphi_*$, which
gives the second. The result reduces to $1-W=\theta_*^2/4$ for $D=0$ and to $W=1$ for
instantaneous emission ($D=1$), and agrees with a direct computation of the variance
of $\theta$. The bracket in Eq.~(\ref{eq:Wsecond}) equals
$1-D^4+2\cos^2\varphi_*(D^4-D^2)\le1$, which proves Eq.~(\ref{eq:wbound}).

For $m\lesssim10^{-28}$~eV the field is not yet oscillating at recombination, and the
DC/AC decomposition is replaced by the full solution of Appendix~\ref{app:num}.

\subsection{Small corrections}
\label{app:wash:corr}

Three effects neglected in Sec.~\ref{sec:washout} are small. (i) Across the shell,
$\theta_{\rm DC}\propto(1+z)^3$ varies with relative width
$\sigma_\delta=\sigma_z/(1+z_*)=0.073$; this raises the mean angle by
$3\sigma_\delta^2=1.6\%$ (shifting the inferred $\tilde M$ by less than $1\%$) and adds a
washout $\frac92\theta_*^2\sigma_\delta^2\approx3\times10^{-6}$. (ii) The field at the
observer gives $\theta(\eta_0)=\theta_*\rho_{\rm loc}/\rho_*\approx3\times10^{-6}$ if
$\phi$ clusters in the Galaxy ($\rho_{\rm loc}=0.4$~GeV\,cm$^{-3}$), with an AC part of
the same size, and $\theta(\eta_0)\simeq\theta_*(1+z_*)^{-3}\approx10^{-11}$ otherwise.
(iii) A primordial misalignment $\chi_i=\vartheta_if$ of the mediator, set to zero in
Appendix~\ref{app:num}, contributes $\delta\theta\le g\chi_i=c_\gamma\alpha\vartheta_i/2\pi$
and a washout of at most $(c_\gamma\alpha\vartheta_i/4\pi)^2\approx
3\times10^{-7}c_\gamma^2\vartheta_i^2$, before the dilution of its free oscillation as
$a^{-3/2}$.

%% ===== app_mediator =====
\section{Mediator model: derivations}
\label{app:med}

\subsection{Tracking solution}
\label{app:med:track}

For $m_\chi\gg H$ we neglect the Hubble friction in the $\chi$ equation of
Eq.~(\ref{eq:eom_coupled}) and insert the source of Eq.~(\ref{eq:dcac}). The DC part
gives the static solution $\chi_{\rm DC}=-\mu\rho_\phi/(m^2m_\chi^2)$. The AC part is a
periodic force $-(\mu\rho_\phi/m^2)\cos(2mt+2\delta)$, whose steady-state response is
$-(\mu\rho_\phi/m^2)\cos(2mt+2\delta)/(m_\chi^2-4m^2)$. Together they give
Eq.~(\ref{eq:chi_track}). Corrections are of relative order $H/m_\chi$. For
$m_\chi=5m$ the AC response is enhanced by $(1-4/25)^{-1}=1.19$.

Inserting $\chi=-\mu\phi^2/m_\chi^2$ into Eq.~(\ref{eq:UVlagrangian}), the terms
$-\frac12m_\chi^2\chi^2-\mu\chi\phi^2$ give $+\mu^2\phi^4/(2m_\chi^2)$, the photon
coupling gives $\theta=g\chi=-g\mu\phi^2/m_\chi^2$, and keeping the photon source as
well gives the $(F\tilde F)^2$ term of Eq.~(\ref{eq:Leff_model}). The effective
potential of the dark matter is
\begin{equation}
V_{\rm eff}=\frac12m^2\phi^2-\frac{\mu^2}{2m_\chi^2}\phi^4 ,
\end{equation}
so all results of Sec.~\ref{sec:formalism} and Appendix~\ref{app:wash} hold with
$c=-g\mu/m_\chi^2$, i.e.\ $\tilde M^{-2}=|g\mu|/m_\chi^2$.

\subsection{Protection of the fine-structure constant}
\label{app:med:alpha}

\paragraph{Symmetry counting.} With $\phi$ CP even and $\chi$ CP odd, $\mu$ is the only
CP-odd parameter, and the dark sector couples to photons only through
$g\chi F\tilde F$. Two rules follow. (i) An operator generated with $N_\mu$ insertions
of $\mu$ has CP parity $(-1)^{N_\mu}$. (ii) $F\tilde F$ is P odd, so a P-even photon
operator such as $F_{\mu\nu}F^{\mu\nu}$ requires an even number $N_g$ of photon
vertices. Moreover, since $\chi F\tilde F=\partial_\mu(\chi K^\mu)-(\partial_\mu\chi)
K^\mu$, a constant $\chi$ has no effect, and every $\chi$ line attached to a photon
vertex carries one power of its momentum. Hence
\begin{equation}
\phi^2F\tilde F:\ C_{\rm odd}=\frac{g\mu}{4m_\chi^2}\ \ (N_\mu=N_g=1,\ \text{tree}),
\qquad
\phi^2F^2:\ C_{\rm even}\propto g^2\mu^2\ \ (N_\mu\ge2,\ N_g\ge2),
\end{equation}
to all orders in perturbation theory. The ratio $C_{\rm even}/C_{\rm odd}$ always
contains at least one power of the dimensionless combination $g\mu$, which is
$\approx3\times10^{-99}$ at the benchmark.

\paragraph{Leading diagram.} Two insertions of $\mu$ give the $\phi^4$ term at tree
level. The first $\phi^2F^2$ contribution arises at one loop. A $\phi$ line connects
the two vertices $\mu\chi\phi^2$, the two $\chi$ lines end on two vertices
$g\chi F\tilde F$, and one photon line closes the loop. The loop contains one $\phi$,
two $\chi$ and one photon propagator. Each photon vertex is
$g\,\epsilon^{\mu\nu\rho\sigma}q_\nu k_\sigma$, with $q$ the external and $k$ the loop
momentum. The external momenta build $F_{\mu\nu}F^{\mu\nu}$, and the loop integral is
\begin{equation}
C_{\rm even}\simeq\frac{g^2\mu^2}{16\pi^2}\,\mathcal I,
\qquad
\mathcal I\sim\int\!\frac{d^4k}{\pi^2}\,
\frac{k^2}{k^2\,(k^2-m^2)\,(k^2-m_\chi^2)^2}\simeq\frac{1}{m_\chi^2}.
\end{equation}
The integrand falls as $k^{-6}$, so the integral converges in the ultraviolet and is
dominated by $k\sim m_\chi$. This gives Eq.~(\ref{eq:ratio_loop}).

\paragraph{Cutoff-dependent contributions.} Heavy physics at a scale $\Lambda$ could
add contributions that grow with $\Lambda$. A conservative bound allows two extra
powers of momentum:
\begin{equation}
\frac{C_{\rm even}}{C_{\rm odd}}\lesssim\frac{g\mu\Lambda^2}{4\pi^2m_\chi^2}
=\frac{2|\beta|\,m^2\Lambda^2}{4\pi^2\rho_\phi(z_*)}\lesssim10^{-14}
\qquad(\Lambda\sim f\simeq2\times10^9~{\rm GeV}).
\end{equation}

\paragraph{Comparison with nucleosynthesis.} Before oscillating, the field is frozen at
$\phi_i^2=R_f\langle\phi^2\rangle_*$, and the variation of $\alpha$ is
$\delta\alpha/\alpha=4C_{\rm even}\phi_i^2=2|\beta|R_f\,C_{\rm even}/C_{\rm odd}$. With
$R_f\lesssim10^5$ in the window, nucleosynthesis ($|\delta\alpha/\alpha|\lesssim10^{-2}$)
requires $C_{\rm even}/C_{\rm odd}\lesssim10^{-5}$. The conservative bound satisfies
this by nine orders of magnitude.

\paragraph{Operators outside the model.} Gravity allows
$c_{\rm Pl}\,\phi^2F^2/M_{\rm Pl}^2$, which gives
$\delta\alpha/\alpha\simeq c_{\rm Pl}\,\phi_i^2/M_{\rm Pl}^2$ in the frozen epoch,
with $\phi_i^2/M_{\rm Pl}^2\simeq(1$--$6)\times10^{-3}$ over the window for
$\xi=0.01$ and ten times larger for $\xi=0.1$. For a loop-induced
$c_{\rm Pl}\sim\alpha/4\pi$ this is $\lesssim5\times10^{-5}$. An unsuppressed
$c_{\rm Pl}\sim1$ is allowed by nucleosynthesis for $\xi=0.01$ but would constrain
$\xi\sim0.1$ at the light end of the window. A Higgs portal $\phi^2|H|^2$, if absent at
tree level, is generated within the model only at order $\mu^2$.

\paragraph{Ultraviolet picture.} If $g$ arises from heavy charged fermions with mass
$m_\psi e^{i\chi/f}\bar\psi_L\psi_R+{\rm h.c.}$, the mediator enters only through the
phase, so $|m_\psi|$, which controls the fermion contribution to $F^2$, is independent
of $\chi$ and no $\chi F^2$ term is generated.

\subsection{Free oscillation of the mediator}
\label{app:med:free}

Since $m_\chi>m$, the mediator unfreezes while its source $S\equiv\mu\phi_i^2$ is still
constant. In radiation domination, $H=1/(2t)$, and the mediator obeys
\begin{equation}
\ddot\chi+\frac{3}{2t}\dot\chi+m_\chi^2\chi=-S,
\qquad \chi(0)=\dot\chi(0)=0 .
\end{equation}
The particular solution is $-S/m_\chi^2$. The homogeneous equation
$y''+\frac{1-2\nu}{x}y'+y=0$ is solved by $x^\nu J_{\pm\nu}(x)$; here
$x=m_\chi t$ and $\nu=-\frac14$. Only $t^{-1/4}J_{1/4}(m_\chi t)$ is regular at $t=0$,
and the initial condition fixes its coefficient:
\begin{equation}
\chi(t)=-\frac{S}{m_\chi^2}\left[1-\Gamma\!\left(\tfrac54\right)
\left(\frac{2}{m_\chi t}\right)^{1/4}J_{1/4}(m_\chi t)\right].
\end{equation}
At late times $J_\nu(x)\simeq\sqrt{2/\pi x}\cos(x-\nu\pi/2-\pi/4)$, so the free
oscillation has amplitude
\begin{equation}
A(t)=\Gamma\!\left(\tfrac54\right)2^{1/4}\sqrt{\tfrac{2}{\pi}}\,
\frac{S}{m_\chi^2}\,(m_\chi t)^{-3/4}
=0.86\,\frac{S}{m_\chi^2}\,(m_\chi t)^{-3/4}\propto a^{-3/2},
\end{equation}
the usual adiabatic scaling, which continues to hold in matter domination. Let
$X\equiv(1+z_{\rm osc})/(1+z_*)$ and $Y\equiv(1+z_u)/(1+z_*)$, where $z_{\rm osc}$ and
$z_u$ are the onsets of the dark matter and mediator oscillations. With
$|\chi_{\rm track,*}|=(S/m_\chi^2)/(2X^3)$, the ratio of the free oscillation to the
tracking value at recombination is $A_*/|\chi_{\rm track,*}|\simeq1.72\,X^3Y^{-3/2}$.
The free oscillation is fast, so it gives the washout
$1-W\simeq(\theta_*A_*/|\chi_{\rm track,*}|)^2/4$. Requiring $1-W\le10^{-2}$ gives
$Y\gtrsim0.20\,X^2$, i.e.\ $m_\chi/m\gtrsim0.03\,X^2$ in radiation domination. These
onset estimates are replaced by the numerical solution in Appendix~\ref{app:num}.

\subsection{Self-interaction}
\label{app:med:self}

With $\chi=-\mu\phi^2/m_\chi^2$, Eq.~(\ref{eq:eom_coupled}) gives
$m_{\rm eff}^2=m^2-2\mu^2\phi^2/m_\chi^2$. Inserting $\mu$ from Eq.~(\ref{eq:Mtilde}) and
$\phi_i^2=R_f\rho_\phi(z_*)/m^2$,
\begin{equation}
\frac{2\mu^2\phi_i^2}{m_\chi^2m^2}=\frac{8\beta^2m_\chi^2R_f}{g^2\rho_\phi(z_*)} .
\end{equation}
Requiring this to be at most $1/3$ gives Eq.~(\ref{eq:mamax}).

%% ===== app_num =====
\section{Numerical solution of the coupled equations}
\label{app:num}

\paragraph{Equations.} We solve Eqs.~(\ref{eq:eom_coupled}) together with
$H=H_0(\Omega_ra^{-4}+\Omega_ma^{-3}+\Omega_\Lambda)^{1/2}$ and \textit{Planck}
parameters, without any onset criterion. With $T=mt$, $u=\phi/\phi_i$,
$v=\chi/A_i$, $A_i\equiv\mu\phi_i^2/m_\chi^2$ and $h=H/m$,
\begin{equation}
u''+3h\,u'+(1+s\,v)\,u=0,
\qquad
v''+3h\,v'+r^2(v+u^2)=0,
\end{equation}
which depend on two parameters only: $r=m_\chi/m$ and the back reaction
$s=2\mu^2\phi_i^2/(m_\chi^2m^2)$.

\paragraph{Integration.} We start deep in the frozen regime, at $H=200\max(1,r)\,m$
in radiation domination, with $u=1$ and $u'=v=v'=0$, i.e.\ without initial
misalignment of the mediator. We integrate with an eighth-order Runge--Kutta method
(DOP853, relative tolerance $10^{-9}$, step at most $2\pi/[25\max(1,r)]$) down to
$z=700$, through the whole last-scattering window.

\paragraph{Observables.} With a Gaussian visibility of width $\sigma_z=80$ around
$z_*=1090$, we evaluate $\mathcal W=\int g\,e^{i\kappa v}$ on a grid that resolves the
mediator period. The constant $\kappa=gA_i$ is fixed iteratively by requiring
$\frac12|\arg\mathcal W|=0.30^\circ$. The washout $1-|\mathcal W|$ then includes the AC
part of $\phi^2$, the free oscillation of the mediator and the variation of
$\rho_\phi$ across the shell, without approximation. The self-interaction $s\,v$ is
monitored over the whole history, with
$s=8\beta^2r^2m^2/[g^2\rho_\phi(z_*)\langle u^2\rangle_*]$ and
$\langle u^2\rangle_*=1/R_f$ taken from the solution. We require
$s\max|v|\le1/3$. Feeding $s$ back into the equations changes the results by less than
$1\%$ at the benchmark.

\paragraph{Results.} The numerical $R_f$ is larger than the onset estimate
$2[(1+z_{\rm osc})/(1+z_*)]^3$ by a factor $\simeq2.8$, and the mediator overshoots its
tracking value by a factor $1.29$. For $m=10^{-26}$~eV the washout decreases as
$r^{-1.5}$ for $r\ge3$, from $16\%$ at $r=3.4$ to $0.06\%$ at $r=115$.
Near $r=2$ the AC part of $\phi^2$ drives the mediator resonantly and the washout
reaches $\sim90\%$. For $r\lesssim3$, where the two onsets overlap, the washout depends
sensitively on their relative phase. We therefore restrict the analysis to $r\ge5$.
The two edges of the window are listed in Table~\ref{tab:window}.
\begin{table}[tbp]
\caption{Edges of the allowed window, in terms of $r=m_\chi/m$, from the numerical
solution of Eqs.~(\ref{eq:eom_coupled}) for $g=6\times10^{-13}$~GeV$^{-1}$ and
$\beta=0.3^\circ$. $R_f$ is the ratio of $\phi^2$ in the frozen epoch to
$\langle\phi^2\rangle$ at last scattering. The lower edge $r_{\min}$ is set by the
free oscillation of the mediator ($1-W<1\%$), and the upper edge $r_{\max}$ by the
self-interaction for two dark matter fractions $\xi$. A dash indicates that no window
exists ($r_{\max}<r_{\min}$).}
\label{tab:window}
\small
\setlength{\tabcolsep}{4pt}
\begin{ruledtabular}
\begin{tabular}{lccccccc}
$m$ [eV] & $3\times10^{-28}$ & $10^{-27}$ & $3\times10^{-27}$ & $10^{-26}$ & $3\times10^{-26}$ & $10^{-25}$ & $3\times10^{-25}$\\
\hline
$R_f$ & 39 & 289 & $2.8\times10^3$ & $1.4\times10^4$ & $5.2\times10^4$ & $3.3\times10^5$ & $2.0\times10^6$\\
$r_{\min}$ ($1-W<1\%$) & 5 & 5 & 5.1 & 16 & 51 & 175 & --\\
$r_{\max}$ ($\xi=0.1$) & $3.9\times10^5$ & $4.3\times10^4$ & $4.6\times10^3$ & 624 & 107 & 13 & 1.7\\
$r_{\max}$ ($\xi=0.01$) & $1.2\times10^5$ & $1.4\times10^4$ & $1.5\times10^3$ & 197 & 34 & 4.0 & 0.54\\
\end{tabular}
\end{ruledtabular}
\end{table}
The edges are fitted by
$r_{\min}\simeq\max[5,\,16(m/10^{-26}~{\rm eV})^{1.05}]$ and $r_{\max}\propto\xi^{1/2}g$,
so that the upper end of the window scales as $m_{\max}\propto(\xi^{1/2}g)^{0.36}$. At
$m=10^{-25}$~eV the fit agrees with the full solution to within $3\%$.

%% ===== app_consistency =====
\section{A consistency relation for dark-matter-sourced axions}
\label{app:cons}

The coupling $\mu\chi\phi^2$ can be read as an axion-dependent dark matter mass,
$m_{\rm DM}^2=m^2+2\mu\chi$. Defining $\epsilon\equiv f\,\partial\ln m_{\rm DM}/\partial\chi$,
which equals $\mu f/m^2$ in our model [Eq.~(\ref{eq:eps})], and using
$\beta=\frac12g\,\Delta\chi$ with $g=c_\gamma\alpha/(2\pi f)$, the mediator excursion
between last scattering and today is $\Delta\chi/f=4\pi\beta/(c_\gamma\alpha)\simeq
9/c_\gamma$ for $\beta=0.3^\circ$. Hence
\begin{equation}
\Delta\ln m_{\rm DM}\Big|_{z_*\to0}=\epsilon\,\frac{\Delta\chi}{f}
\simeq\frac{9\,\epsilon}{c_\gamma}.
\label{eq:consistency}
\end{equation}
The relation is independent of $m_\chi$, $f$ and the expansion history, and holds for
any mechanism in which dark matter sources the birefringent axion through an
axion-dependent mass with roughly constant $\epsilon$, including dark-monopole
scenarios~\cite{Xiao:2026mon} and coupled dark energy~\cite{Barman:2025desi}. If CMB
data limit the change of the dark matter mass since recombination to a few
percent~\cite{Pettorino:2012ts,Gomez-Valent:2026cde}, then $c_\gamma/\epsilon\gtrsim200$.
In the present model this is satisfied automatically, since
$\epsilon\lesssim3\times10^{-3}$.

\end{document}